\documentclass[11pt,letterpaper]{article}
\usepackage[letterpaper,margin=1in]{geometry}
\usepackage[T1]{fontenc}
\usepackage{amsmath}
\usepackage{newtxtext}
\usepackage{newtxmath}
\usepackage{microtype}
\usepackage{booktabs}
\usepackage{array}
\usepackage{threeparttable}
\usepackage{graphicx}
\usepackage{placeins}
\usepackage{titlesec}
\usepackage[nospace]{cite}
\usepackage[font=small,labelfont=bf,labelsep=period]{caption}
\usepackage{xurl}
\usepackage[hidelinks]{hyperref}
\pdfglyphtounicode{summationtext}{2211}

\hypersetup{
  pdftitle={Accelerating Rare Disease Drug Development Through AI-Enabled Statistical Analysis with TMLE},
  pdfauthor={Hana Lee, Tianyue Zhou, Wonyul Lee, Susan Gruber, Mark van der Laan},
  pdflang={en-US},
  bookmarksnumbered=true
}
\newcommand{\aref}{\alpha_{\mathrm{ref}}}
\DeclareMathOperator{\expit}{expit}

\counterwithin{equation}{section}
\counterwithin{table}{section}
\counterwithin{figure}{section}

\titleformat{\section}{\normalfont\large\bfseries}{Appendix~\thesection.}{0.4em}{}
\titleformat{\subsection}{\normalfont\normalsize\bfseries}{\thesubsection.}{0.5em}{}

\makeatletter
\newenvironment{maintext}{\c@secnumdepth=\z@ \titleformat*{\section}{\normalfont\large\bfseries\raggedright}\titleformat*{\subsection}{\normalfont\normalsize\bfseries\raggedright}\titleformat*{\subsubsection}{\normalfont\normalsize\bfseries\raggedright}\frenchspacing \hyphenpenalty=\@M \let\mt@centering\centering \def\centering{\mt@centering \leftskip\z@ \@plus \linewidth \rightskip\leftskip}}{\par}
\newenvironment{maintable}{\par\addvspace{\intextsep}\noindent\begin{minipage}{\linewidth}\small}{\end{minipage}\par\addvspace{\intextsep}}
\newenvironment{mainreferences}{\list{}{\settowidth\labelwidth{[99]}\leftmargin\labelwidth \advance\leftmargin\labelsep}\sloppy \clubpenalty4000 \@clubpenalty\clubpenalty \widowpenalty4000 \sfcode`\.\@m \raggedright\small \useOriginalUrlSetting \setlength{\itemsep}{0pt}\setlength{\parsep}{0pt}}{\endlist}
\newcommand*{\mainref}[1]{\item[{\raisebox{\ht\strutbox}[0pt][0pt]{\hypertarget{mref.#1}{}}[#1]}\hfill]}
\newcommand*{\mcite}[1]{\hyperlink{mref.#1}{#1}}
\makeatother

\begin{document}

\begin{maintext}
\begin{center}
{\Large\bfseries Accelerating Rare Disease Drug Development Through AI-Enabled Statistical Analysis with TMLE\par}
\vspace{1.2em}
{\large Hana Lee\textsuperscript{a}, Tianyue Zhou\textsuperscript{b}, Wonyul Lee\textsuperscript{c}, Susan Gruber\textsuperscript{d}, Mark van der Laan\textsuperscript{b,d}\par}
\vspace{0.8em}
{\small \textsuperscript{a}Office of Medical Policy, Center for Drug Evaluation and Research, U.S. Food and Drug Administration, Silver Spring, MD, USA\par
\textsuperscript{b}Division of Biostatistics, School of Public Health, University of California, Berkeley, CA, USA\par
\textsuperscript{c}Office of Biostatistics, Center for Drug Evaluation and Research, U.S. Food and Drug Administration, Silver Spring, MD, USA\par
\textsuperscript{d}Targeted ML Solutions, Cambridge, MA, USA\par}
\end{center}
\vspace{0.5em}
\noindent \textbf{Corresponding author:} Hana Lee, \mbox{hana.lee@fda.hhs.gov}\par
\par
\smallskip
\noindent \textbf{Disclaimer:} The views expressed in this article are those of the authors and do not necessarily represent the views or policies of the U.S. Food and Drug Administration.\par

\section{Abstract}

Rare disease clinical trials face formidable challenges: small sample sizes, limited natural history data, heterogeneous disease presentations, and a scarcity of validated clinical endpoints. These factors severely constrain a trial's ability to detect treatment benefits and demand innovative analytical approaches that can maximize the use of existing information from trial data while preserving rigorous inferential validity. The U.S. Food and Drug Administration has long supported the adoption of innovative approaches to accelerate rare disease drug development, including artificial intelligence (AI) and machine learning (ML)-enabled analytical approaches. Here, we provide an overview of these regulatory efforts and examine the utility of an AI/ML-enabled statistical method called targeted maximum likelihood estimation (TMLE), which integrates ensemble ML algorithms into the estimation of causal treatment effects. We evaluate the potential of TMLE to support rare disease trials via simulation studies grounded in a real-world use case. We also discuss the implications of these findings for rare disease drug development programs and outline regulatory considerations for the use of TMLE in regulatory submissions.

\section{1. Introduction}

Rare diseases---defined as conditions affecting fewer than 200,000 persons in the United States (US) by Section 526(a)(2)(A) of the Federal Food, Drug, and Cosmetic Act---collectively impose an enormous burden on patients, families, and health systems \mbox{[\mcite{1}]}. In diseases affecting only a few hundred or thousand patients worldwide, enrolling even 50--100 participants in a randomized controlled trial (RCT) may represent a substantial fraction of the eligible population. Consequently, developing safe and effective medical products for rare diseases remains scientifically and operationally challenging \mbox{[\mcite{2}]}.

A key challenge in rare disease RCTs is limited statistical power, i.e., the risk that a true treatment effect goes undetected. This is especially pronounced when the prognostic structure of the disease is poorly understood, as in the case of limited natural history data---a common feature of rare diseases. In this setting, it is difficult to select and correctly pre-specify analysis models that adjust for important prognostic factors of the outcome, yet such pre-specification is expected for any trials intended to support a marketing application \mbox{[\mcite{3},\mcite{4}]}.

Heterogeneity in clinical presentation further complicates analysis. Many rare diseases affect multiple organ systems and manifest differently across patients, making it difficult to identify a single sensitive and specific clinical endpoint. Trials that measure multiple outcomes often require multiplicity adjustment in the context of regulatory submissions, which may further reduce statistical power.

Artificial intelligence (AI) and machine learning (ML)-enabled methods have attracted considerable attention as flexible, data-driven alternatives to standard parametric modeling which imposes a specific prognostic structure in the outcome analysis. However, the naive application of ML to clinical trial analysis carries its own risks: standard ML algorithms optimized for predictive accuracy do not necessarily yield valid causal effect estimates or inference, potentially leading to inflated Type I error (i.e., inflated chance of incorrectly concluding a treatment is effective) and poor confidence interval coverage (i.e., inadequate probability of capturing the true effect) \mbox{[\mcite{5},\mcite{6}]}. This raises concerns about their use for regulatory purposes.

Targeted Maximum Likelihood Estimation (TMLE) \mbox{[\mcite{7},\mcite{8}]} is a statistical method that harnesses the flexibility of AI/ML specifically for the task of causal inference. ML handles complex prognostic structure without requiring the investigator to pre-specify its functional form, while the full estimation process preserves desirable statistical properties.

The U.S. Food and Drug Administration (FDA) has been developing and supporting numerous programs to accelerate drug development for rare diseases. Section 2 begins with a review of background and regulatory context, providing the modern framework for rare disease drug development in the US and the evolving regulatory efforts, including support for innovative approaches, of the FDA. Section 3 demonstrates the potential utility of TMLE to address key challenges of rare disease clinical trials. Section 4 discusses regulatory considerations with the use of TMLE in a regulatory submission. Section 5 concludes this article.

\section{2. Background and Regulatory Context}

\subsection{2.1 U.S. Legislation and FDA Efforts to Support and Accelerate Rare Disease Drug Development}

The modern framework for rare disease drug development in the US traces its origins to the Orphan Drug Act (ODA) of 1983, a landmark statute enacted in response to the longstanding commercial neglect of treatments for conditions affecting small patient populations \mbox{[\mcite{1},\mcite{9}]}. Before its passage, fewer than 40 drugs had been approved for rare diseases \mbox{[\mcite{10}]}. The ODA addressed the market failure directly by offering pharmaceutical sponsors a suite of incentives: seven years of post-approval market exclusivity, tax credits for qualified clinical research expenses, and waiver of FDA user fees for orphan-designated products \mbox{[\mcite{11}]}. Subsequently, the Food and Drug Administration Modernization Act of 1997 and the 21st Century Cures Act of 2016 broadened FDA's flexibility in evaluating evidence for serious and rare conditions, including provisions to support the use of adaptive trial designs, real-world evidence (RWE), and patient experience data. The FDA Reauthorization Act of 2017 (FDARA) and subsequent Prescription Drug User Fee Act reauthorizations reinforced commitments to expedited review pathways applicable to rare disease products, including fast track, breakthrough therapy, accelerated approval, and priority review designations.

In accordance with the 21st Century Cures Act and FDARA 2017 Title I, FDA has issued a series of patient-focused drug development guidance documents intended to facilitate the meaningful integration of the patient and caregiver perspective in rare disease drug development and evaluation \mbox{[\mcite{12}]}. A rare pediatric disease priority review voucher program, established in 2012 and most recently reauthorized in early 2026, further incentivizes development of treatments for rare diseases affecting children by awarding transferable vouchers redeemable for priority review of a future application \mbox{[\mcite{13}]}.

Since the ODA of 1983, the Office of Orphan Products Development has administered orphan designation and related grant programs, serving as the agency's primary interface with the rare disease community. Over four decades since the ODA, the FDA has progressively institutionalized its commitment to rare disease drug development through dedicated programs \mbox{[\mcite{14}]}. For example, two major recent institutional efforts include: (1) the Accelerating Rare Disease Cures (ARC) program, a cross-disciplinary initiative aimed at identifying and resolving scientific and regulatory bottlenecks specific to rare disease development \mbox{[\mcite{15}]}; (2) the Rare Disease Innovation Hub (RDIH), a collaboration and coordinating body between the agency and the rare disease community \mbox{[\mcite{16}]}. The ARC has been contributing to new rare disease drug approvals, external engagements and outreach efforts including patient-focused drug development meetings and patient listening sessions. The Hub has been working across FDA\textquotesingle{}s medical product centers and rare disease programs to support collaboration and consistency, advance rare disease medical product development, and serve as the primary point of engagement for rare disease regulatory and policy issues - including for patients, medical product developers, researchers, and other government partners. Recently CDER and CBER provided a joint framework ``Rare Disease Evidence Principles'' to facilitate the approval of drugs for very small patient populations with significant unmet medical need, offering clearer guidance on acceptable evidence standards for these populations \mbox{[\mcite{17}]}.

In addition, FDA has established partnerships with external stakeholders through several mechanisms to support advancement in rare disease, including broad agency announcements (BAA), memoranda of understanding (MOUs), public-private partnerships (PPP), and research collaboration agreements (RCA). From 2020 to present, FDA has awarded research contracts through BAAs to support the development of innovative methods and novel research tools to advance rare disease drug development and evaluation, including investigations into the natural history of rare cancers \mbox{[\mcite{18}]}, seamless designs for multicomponent endpoints \mbox{[\mcite{18}]}, novel adaptive trial designs and Bayesian analyses \mbox{[\mcite{19}]}, curation and mapping of clinical phenotyping data for the development of disease progression models \mbox{[\mcite{20}]}, and novel hybrid randomized trial designs for longitudinal outcomes \mbox{[\mcite{21}]}.

In 2018, FDA established an MOU with the National Organization for Rare Disorders with the goal of promoting scientific progress, patient education, drug safety communications, training, research, and adverse event reporting in rare disease \mbox{[\mcite{22}]}. Another major MOU in the rare disease space is the partnership with the National Institutes of Health (NIH) and National Center for Advancing Translational Sciences in 2022, focused on establishing a framework to sponsor scientific and regulatory meetings, workshops, and seminars to advance rare disease drug development \mbox{[\mcite{23}]}. Again in 2022, FDA and NIH launched a PPP for rare neurodegenerative diseases to advance treatments for rare neurodegenerative diseases, in partnership with the Critical Path Institute \mbox{[\mcite{24}]}.

At a more granular level, each center, office, and program within FDA has independently launched various scientific initiatives to foster innovation in regulatory science. For example, the Oncology Center of Excellence---a central hub that unites experts across the FDA to conduct expedited review of medical products for oncologic and hematologic malignancies \mbox{[\mcite{25}]}---has collaborated on numerous research projects with external stakeholders through various channels including RCAs, BAAs, Centers of Excellence in Regulatory Science and Innovation program, and U01 grants. These research projects span from exploring real-world data (RWD) quality and benchmarking against RCTs, identifying and evaluating incidence, adverse events, and risk factors, as well as developing and examining novel methodologies for the design and analysis of oncology clinical trials \mbox{[\mcite{26}]}.

In addition, the Office of Medical Policy and the Office of Biostatistics in CDER/FDA have supported and collaborated with the American Statistical Association (ASA), various academic and healthcare institutions, biopharmaceutical companies, and other healthcare organizations to explore challenges and strategies in rare disease drug development and evaluation, as well as to promote and facilitate adoption of innovative methods for the design and analysis of rare disease studies. The ASA RWE scientific working group, which has been a PPP with CDER/FDA since 2021, published multiple manuscripts in collaboration with FDA specifically on issues related to the use of RWD and RWE for rare disease drug development, challenges and potential strategies, decentralized clinical trials, statistical considerations and methodologic review with respect to the use of external controls, hybrid trials, and the use of AI for the design and analysis of rare disease studies \mbox{[\mcite{27}--\mcite{31}]}. A 2026 working group manuscript on AI, ML, and RWE briefly noted the potential of AI/ML-enabled methods for rare disease analysis \mbox{[\mcite{31}]}.

A recent RCA between FDA, academia, and an analytics company---the subject of this article---further explores and demonstrates the utility of an AI/ML-enabled method for the analysis of rare disease trials in greater detail. Below, we describe the RCA project including the motivation of considering the proposed AI/ML method, investigation settings, findings from the research, and regulatory implications and considerations.

\subsection{2.2 Key Challenges in Rare Disease Studies: A Case Study}

Throughout this article, we will use a trial for Niemann-Pick disease type C (NPC) to illustrate key challenges in rare disease analyses and the potential utility of an AI/ML-enabled statistical method. NPC is a rare, progressive neurovisceral disorder caused by bi-allelic mutations in \textit{NPC1} or \textit{NPC2}, which impair intracellular lipid trafficking and lead to toxic accumulation of cholesterol and glycosphingolipids in late endosomes and lysosomes \mbox{[\mcite{32}]}. This lipid accumulation drives neurodegeneration and cellular degeneration across multiple organ systems. It typically progresses to respiratory failure and death. A reported median age of death among NPC patients is 13 years, with a range from 0.1 to 69 years \mbox{[\mcite{33}]}.

Miplyffa (arimoclomol), approved in 2024 for use in combination with miglustat to treat neurological manifestations of NPC in adult and pediatric patients aged 2 years and older, is the first FDA-approved treatment for NPC. Before the approval of arimoclomol, NPC represented a significant unmet medical need in the US.

The NPC trial, the pivotal study supporting the approval of arimoclomol, was a 12-month, randomized, double-blind, placebo-controlled trial \mbox{[\mcite{34},\mcite{35}]}. Most subjects (78\%) were receiving concomitant miglustat therapy. The primary analysis examined the mean change from baseline to month 12 on the 4-Domain NPC Clinical Severity Scale (4DNPCCSS) \mbox{[\mcite{35}]}, which assesses severity across four clinical outcomes---ambulation, speech, fine motor skills, and swallowing---which focuses on key physical functions.

The NPC trial enrolled 50 patients in total, randomized to the arimoclomol arm (n = 34) and placebo arm (n = 16). The mean change in R4DNPCCSS score from baseline to month 12 was 0.6 (SD = 2.2) in the arimoclomol arm and 1.9 (SD = 3.1) in the placebo arm. In model-based analyses under various scenarios (e.g., different estimands, missing data approaches), the estimated difference in mean changes between the arimoclomol and placebo arms consistently indicated greater reduction in R4DNPCCSS in the arimoclomol arm.

The key challenges in the NPC clinical trial, which are common to any rare disease trial include: (1) extremely small sample size, (2) little to no natural history data to inform prognostic factors or appropriate endpoints, and (3) heterogeneity in disease presentations. The small sample size severely limits statistical power, meaning that the trial may fail to detect a true treatment effect. Analyses of rare disease trials therefore often employ covariate adjustment, which is known to improve statistical power when adjusted covariates are associated with the outcome, i.e., when they are truly prognostic. FDA's guidance on covariate adjustment \mbox{[\mcite{36}]} encourages sponsors to perform covariate-adjusted analyses based on prognostic baseline covariates; however, the guidance specifically requires that prognostic factors be pre-specified in the statistical analysis plan (SAP) before any data unblinding.

In practice, only a limited number of covariates (often no more than six) are considered in an SAP of a rare disease trial due to small sample size. If a key prognostic factor is omitted, the power gain from adjustment may be minimal; adjusting for non-prognostic factors yields no power gain. Thus, the fundamental dilemma of covariate-adjusted analysis in rare disease trials is that power gain is not guaranteed unless the adjusted covariates are truly prognostic, but the true prognostic factors are often unknown. Yet again, with the use of standard analytic approaches such as Analysis of Covariance (ANCOVA), pre-specification of prognostic factors along with their functional forms in an analysis model (e.g., linear, quadratic, with or without interaction term) is an important regulatory expectation.

Finally, patients with rare diseases often present with different symptoms and respond differently to the same treatment. Some patients may develop degeneration in speech, while others may experience loss of ambulation. In the NPC trial, a composite endpoint based on four domains was considered to account for heterogeneity in disease presentations. However, if the treatment is effective on only one or two specific endpoints, the composite outcome may dilute the treatment effect, further complicating detection of a clinically meaningful effect.

Given these challenges, the goals of the FDA-academia-industry RCA are to improve statistical power in rare disease analyses using an AI/ML-enabled method, TMLE. This RCA, entitled ``Innovations in Targeted Learning to Enhance Power of Rare Disease Data Analysis,'' comprises three specific tasks:

\begin{itemize}
\item Task 1: Apply TMLE for analysis of point-treatment rare disease RCT data.
\item Task 2: Apply TMLE for analysis of longitudinal rare disease RCT data with and without informative dropouts.
\item Task 3: Develop a TMLE-based approach with improved statistical power to detect a treatment effect when multiple endpoints are considered.
\end{itemize}

This article focuses on Tasks 1 and 3, the results of which are publicly available online \mbox{[\mcite{37},\mcite{38}]}; Task 2 is ongoing.

\section{3. TMLE for Analysis of Rare Disease Trials}

\subsection{3.1 Statistical Power, Machine Learning, and TMLE}

Statistical power in any analysis, whether for rare or common disease studies, is governed by the interplay of sample size, effect magnitude, outcome variability, and analytical efficiency. Because sample size is often fixed by disease prevalence, power gains typically come from improvements in analytic efficiency. As noted above, covariate adjustment improves statistical power, as long as the adjustment model captures at least some of the prognostic structure. This requires that (1) adjusted covariates are truly prognostic, and (2) the functional relationship between covariates and outcome is (reasonably) correctly specified. When either condition is not satisfied, the model is ``misspecified.''

ML-based approaches have been considered a viable option to mitigate model misspecification, as they can identify prognostic factors in a data-driven manner without requiring pre-specification of a functional form. However, the naive application of ML is known to yield invalid causal inference because it optimizes for predictive accuracy rather than causal effect estimation, and often has no theoretical basis for inference \mbox{[\mcite{5},\mcite{6},\mcite{39}]}. In the FDA's RCA, TMLE was considered as a potential solution to bridge this gap: leveraging ensemble ML for prognostic factor identification and flexible modeling, while ensuring valid inference \mbox{[\mcite{7},\mcite{8}]}.

TMLE operates within the potential outcomes (counterfactual) framework for causal inference \mbox{[\mcite{40},\mcite{41}]}. We focus on the average treatment effect (ATE), defined as the expected difference in outcomes if all patients had received treatment versus if all had received control, as the target of estimation.

TMLE begins by modeling the outcome data using Super Learning (SL), an ensemble ML method that combines a user-specified library of candidate algorithms (e.g., lasso, random forests, regression trees) optimally via cross-validation (CV) \mbox{[\mcite{42},\mcite{43}]}. Although SL requires pre-specification of key attributes related to the use of ML (see Section 4), SL does not require the analyst to pre-specify a single model or set of prognostic factors: it searches across user-specified covariates and the candidate library to identify the best combination of algorithms to fit the outcome data given treatment and covariate information. This simultaneously accomplishes prognostic factor identification and model selection without pre-specification of the prognostic structure. In addition, randomization may leave chance imbalances in baseline covariates between treatment groups in small trials. In such cases, SL may further help improve statistical power by modeling the association between treatment assignment and baseline covariates.

The SL-based estimates of potential outcomes are then updated through a ``targeting'' step, which ensures the resulting estimator retains the desired properties for valid causal inference (e.g., unbiasedness, Type I error control, correct confidence interval coverage) while improving analytic efficiency, at least in large samples. The simulation studies presented below demonstrate that TMLE can retain these properties even in small samples.

Finally, the updated potential outcome estimates are then used to calculate the ATE. Because the whole process is designed to support causal decision-making, TMLE is often referred to as a Causal AI tool.

For further technical detail, see Schuler and Rose \mbox{[\mcite{44}]} (less-technical introduction) or van der Laan and Rose \mbox{[\mcite{8}]} (comprehensive overview of its statistical properties).

\subsection{3.2 Demonstrating the Utility of TMLE for Analysis of Rare Disease Trials}

Below, we demonstrate the utility of TMLE for the analysis of rare disease trials using findings from simulation studies that closely mimic the NPC trial. The simulation design was guided by information provided in the FDA's advisory committee package and the FDA's integrated review on arimoclomol \mbox{[\mcite{34},\mcite{35}]}. For all Task 1 scenarios, the following characteristics were used: N = 50 participants; 2:1 randomization (treated:control); a clinical severity score (0--20; a composite from four domains) at 12 months as the primary outcome, evaluated as the difference in mean change from baseline to 12 months between the arimoclomol and placebo arms; and five baseline covariates (three prognostic: years since first symptom, miglustat use, baseline severity score; two non-prognostic: age and sex). Under each scenario, 1,000 datasets were generated to evaluate key performance metrics including bias, standard error, mean-squared error, Type I error (under the null; no treatment effect) or power (under the alternative; treatment is effective), and coverage. Unless otherwise stated, severity scores were generated from an ANCOVA model adjusting for treatment indicator and all the three prognostic factors, with no interaction term. We refer to this model as ANCOVA1.

Two versions of TMLE were explored: TMLE1, which used the randomization ratio of 2:1 as the probability of receiving treatment, and TMLE2, which used the estimated propensity score. They both used the same Super Learner libraries. Candidate algorithms were restricted to penalized and unpenalized generalized linear models provided with different covariate subsets. Performance of both was compared against an unadjusted model (a linear model adjusting for treatment indicator only), ANCOVA1, and ANCOVA2 which adjusted for only two of the three prognostic factors (miglustat use and baseline severity score), representing an obviously misspecified version of ANCOVA.

Because bias was minimal across methods, we focus on statistical power, while confirming appropriate coverage and Type I error control as primary regulatory metrics. Additional simulation details and results are provided in the Supplementary material.

\subsubsection{3.2.1 Task 1: Power Gain in the Point-Treatment Setting}

This setting explored the utility of TMLE in a point-treatment setting with no missing data. Data were generated from ANCOVA1, whose performance serves as the benchmark.

Under the null hypothesis (true ATE = 0), all methods controlled Type I error near 5\%. Across all scenarios, all methods yielded proper coverage of approximately 0.95 (supplementary material).

Under the alternative hypothesis (true ATE = $-$1.3; treatment effectively lowers the severity score), key observations were as follows (Table 1):

\begin{itemize}
\item The unadjusted model had a power of only 36.2\%. ANCOVA2 improved power to 76.0\%, underscoring the critical importance of covariate adjustment in rare disease trials, even when the covariates do not constitute a fully prognostic set.
\item Comparing the powers of ANCOVA1 and ANCOVA2, omitting one prognostic factor led to a 10\% loss in power. In this context, a 10\% reduction in power translates to needing 10--15 additional patients to achieve the same statistical power---a substantial proportion for a small-sample trial, imposing substantially greater patient recruitment and operational burden.
\item TMLE1 and TMLE2 achieved power of 87.7\% and 82.6\%, respectively, closely matching ANCOVA1.
\item The SL procedure incorporated all three prognostic factors in 93.5\% of the 1,000 iterations; in the remaining 6.5\% of cases, one prognostic factor was excluded (supplementary material). Of note, SL identifies prognostic factors without overfitting through CV, meaning that the selected factors reflect genuine predictive signal in the data rather than noise, and their inclusion is expected to generalize to independent, but clinically related, datasets.
\end{itemize}

\begin{maintable}
Table 1. Point-Treatment Simulation: True ATE = $-$1.3 (1,000 iterations, N = 50 total with 2:1 [treated:control] randomization) under a linear association between prognostic factors and outcome.\par
\vspace{4pt}
\begin{tabular*}{\linewidth}{@{\extracolsep{\fill}}llll@{}}
\toprule
\textbf{Estimator} & \textbf{Power* (\%)} & \textbf{Type I Error Rate} & \textbf{Coverage} \\
\midrule
Unadjusted & 36.2 & 0.044 & 0.956 \\
ANCOVA1 & 87.8 & 0.035 & 0.965 \\
ANCOVA2 & 76.0 & 0.042 & 0.958 \\
TMLE1 & 87.7 & 0.041 & 0.959 \\
TMLE2 & 82.6 & 0.036 & 0.964 \\
\bottomrule
\end{tabular*}\par
\vspace{3pt}
*Power is computed with true ATE = $-$1.3 and the Type I error rate with true ATE = 0, both for two-sided tests at the 5\% level; coverage refers to 95\% confidence intervals. Adapted from \mbox{[\mcite{37}]}.\par
\end{maintable}

In a separate simulation generating data from a nonlinear relationship between the three prognostic factors and the outcome (i.e., ANCOVA1 is itself misspecified), TMLE achieved higher power than both ANCOVA variants (Table 2). The power gain from correct prognostic factor adjustment using ANCOVA was only approximately 3\% (ANCOVA1=53.4\% vs. ANCOVA2=50.3\%), whereas TMLE improved power up to 67.7\%, suggesting a potentially significant advantage of adopting a data-adaptive identification and estimation approach, particularly when the true underlying prognostic structure is complex.

\begin{maintable}
Table 2. Point-Treatment Simulation: True ATE = $-$1.3 (1,000 iterations, N = 50 total with 2:1 [treated:control] randomization) under a nonlinear association between prognostic factors and outcome.\par
\vspace{4pt}
\begin{tabular*}{\linewidth}{@{\extracolsep{\fill}}llll@{}}
\toprule
\textbf{Estimator} & \textbf{Power* (\%)} & \textbf{Type I Error Rate} & \textbf{Coverage} \\
\midrule
Unadjusted & 41.3 & 0.038 & 0.962 \\
ANCOVA1 & 53.4 & 0.034 & 0.966 \\
ANCOVA2 & 50.3 & 0.041 & 0.959 \\
TMLE1 & 57.0 & 0.054 & 0.946 \\
TMLE2 & 67.7 & 0.046 & 0.954 \\
\bottomrule
\end{tabular*}\par
\vspace{3pt}
*Power is computed with true ATE = $-$1.3 and the Type I error rate with true ATE = 0, both for two-sided tests at the 5\% level; coverage refers to 95\% confidence intervals. Adapted from \mbox{[\mcite{37}]}.\par
\end{maintable}

\subsubsection{3.2.2 Task 3: Power Gain in the Multiple Endpoints Setting}

Many rare diseases produce treatment effects across multiple functional domains due to heterogeneity in disease presentation. In such settings, no single outcome may be both sufficiently sensitive and clinically compelling as a primary endpoint. The NPC trial, for example, considered the 4-domain score which simultaneously assessed severity in swallowing, speech, fine motor function, and ambulation. Standard approaches for multiple endpoints include (1) global tests (e.g., O'Brien \mbox{[\mcite{45}]}), designed to perform well when effects are uniform across endpoints, and (2) per-outcome testing with multiplicity adjustment (e.g., Holm \mbox{[\mcite{46}]}, Hochberg \mbox{[\mcite{47}]}), designed to perform well when a single strong effect exists. Because the direction and magnitude of effects across endpoints are often unknown a priori in rare disease, pre-specifying an analytic approach with maximal power is challenging.

The RCA team developed a cross-validated TMLE (CV-TMLE) approach that uses observed data to identify a weighted combination of outcomes that maximizes statistical power to detect any treatment effect. Performance of CV-TMLE was compared against O'Brien, Holm, and Hochberg---the three most widely used approaches in rare disease trials---under three scenarios of treatment effect heterogeneity across two endpoints (Table 3).

\begin{maintable}
Table 3. Multiple Endpoints Simulation: Statistical Power (\%). The most powerful approach in each scenario is indicated by \textsuperscript{\textdaggerdbl{}}; the performance rank of CV-TMLE is shown in parentheses.\par
\vspace{4pt}
\begin{tabular*}{\linewidth}{@{\extracolsep{\fill}}llllll@{}}
\toprule
\textbf{Scenario} & \textbf{Effect on outcome 1/} & \multicolumn{4}{c@{}}{\textbf{Statistical power* (\%)}} \\
\cmidrule(l){3-6}
 & \textbf{outcome 2} & \textbf{O'Brien} & \textbf{Holm} & \textbf{Hochberg} & \textbf{CV-TMLE (rank)} \\
\midrule
Equal moderate effect & 0.5 / 0.5 & 64.5\textsuperscript{\textdaggerdbl{}} & 47.2 & 48.7 & 56.2 (2) \\
Single strong effect & 1.0 / 0 & 65.7 & 85.8 & 85.8 & 87.3\textsuperscript{\textdaggerdbl{}} (1) \\
Strong unequal effects & 0.8 / 0.2 & 64.8 & 66.8 & 67.2 & 70.0\textsuperscript{\textdaggerdbl{}} (1) \\
\bottomrule
\end{tabular*}\par
\vspace{3pt}
*Adapted from \mbox{[\mcite{38}]}: N = 50 with 1:1 randomization, two baseline covariates and two continuous endpoints; 1,000 replications; one-sided tests at the 2.5\% level; all methods used TMLE-based covariate adjustment.\par
\end{maintable}

Under equal moderate effects, the global test was most powerful (64.5\%), followed by CV-TMLE (56.2\%). Holm and Hochberg fell below 50\% power in this scenario (47.2\% and 48.7\%, respectively). When only one endpoint had a strong effect, CV-TMLE was most powerful (87.3\%), with Holm and Hochberg performing similarly at 85.8\% and outperforming the global test (65.7\%). Under strong but unequal effects across endpoints---arguably the most plausible scenario in rare disease---CV-TMLE was most powerful (70.0\%). Overall, CV-TMLE was either the most powerful or the second most powerful method across all scenarios.

All methods controlled the Type I error rate at the nominal one-sided 2.5\% level under the global null (empirical rates 2.1\%--2.3\%; supplementary material).

\section{4. Regulatory Considerations}

The findings from the FDA's RCA suggest that TMLE has considerable potential to improve statistical power in rare disease trials. Adoption of TMLE for regulatory purposes carries the same regulatory expectations as standard analytic approaches, most importantly the pre-specification of its context of use along with key attributes and operating characteristics. The following aspects are particularly important for regulatory submissions involving TMLE or any AI/ML-enabled analytic method.

\subsection{4.1 Alignment with the ICH E9(R1) Estimand Framework}

TMLE is naturally compatible with the ICH E9(R1) estimand framework \mbox{[\mcite{48}]}. The target parameter (ATE or others), intercurrent events (ICEs), and ICE-handling strategies must be pre-specified to articulate the treatment effect of interest, in alignment with the clinical question.

\subsection{4.2 Pre-Specification Requirements}

Key regulatory considerations regarding the use of data-adaptive methods include rigorous pre-specification to prevent selective reporting. When TMLE is considered as a primary analysis method, the SAP should specify the target parameter definition, the library of ML algorithms (for both outcome and propensity score models), the CV process, details with the targeting step \mbox{[\mcite{49}]}, the random seed, and the computing and software environment. Simulation studies demonstrating operating characteristics of the proposed TMLE in a clinically relevant setting are strongly encouraged. For CV-TMLE with multiple endpoints, the outcome list, reference weight vector, candidate weight grid, and shrinkage criterion must all be pre-specified. See also the FDA's draft guidance on AI \mbox{[\mcite{50}]} for more detailed pre-specification requirements for AI-driven methods in regulatory submissions.

\subsection{4.3 Early Engagement with FDA}

Sponsors considering TMLE as a primary analysis method are encouraged to engage early with FDA through pre-IND meetings or Type B or Type C meetings to discuss the proposed analytical plan and sensitivity analyses comparing TMLE to traditional parametric methods.

\section{5. Summary and Conclusions}

This article provides a brief overview of the modern framework for rare disease drug development and evolving regulatory efforts in the U.S., focusing on landmark legislation and the FDA's efforts to support drug development in this area, including the agency's support for innovative approaches to accelerate rare disease drug development. We illustrate the key challenges in rare disease trials and how TMLE, an AI/ML-enabled statistical method, can address them.

Findings from the FDA's RCA demonstrate that TMLE is a potential alternative to standard analytic approaches for rare disease trials. In a point treatment setting, TMLE was almost as powerful as the benchmark ANCOVA model, which was used to generate the outcome and prognostic structure. Compared to a misspecified ANCOVA that missed a single prognostic factor, which is highly plausible in practice, TMLE improved power by 5--10\%. In this simulation setting, a 10\% gain in power translates to recruiting 10--15 fewer patients in a trial to achieve the same level of power. This could substantially alleviate the patient and operational burden of conducting a trial.

When the underlying prognostic structure is no longer linear, ANCOVA suffered even when it was able to adjust for all prognostic factors. The power gain from TMLE could be as small as 3\% (but no worse at any point), or as high as \textgreater{}17\%, suggesting a potentially significant improvement for small trials.

Under various effect structures across multiple endpoints, CV-TMLE demonstrated robust performance---it was either the most powerful or the second most powerful method across all scenarios. As the direction and magnitude of effects across multiple clinical outcomes are often unknown a priori in rare diseases, which challenges the pre-specification of an optimal analytic approach, a data-adaptive approach may be an appealing consideration.

We note that TMLE complements a broader portfolio of innovative statistical approaches under active regulatory consideration, including Bayesian analysis \mbox{[\mcite{51}]}, master protocols \mbox{[\mcite{52}]}, and externally controlled trials \mbox{[\mcite{53}]}. One distinct feature of TMLE is its applicability across various study designs---both integrated, multi-source data and RCT-only analyses---to provide statistical power gains, whereas the other methodologies rely on external data for the same purpose, which requires additional assumption of comparability or exchangeability.

AI/ML has traditionally been viewed as a tool for the analysis of high-dimensional observational data. The FDA's RCA challenges this perception, demonstrating that AI/ML can be a viable solution to the challenges of small-sample, and even extremely small-sample RCTs. As the rare disease landscape continues to evolve, broader adoption of such innovative methods in drug development programs can help accelerate access to safe and effective therapies for the rare disease community.

\section{Declaration of competing interest}

Mark van der Laan reports receiving grant funding from Novo Nordisk, and Tianyue Zhou reports tuition and stipend support from the same grant, both outside the submitted work. The other authors declare no competing interests.

\section{Funding}

This research did not receive any specific grant from funding agencies in the public, commercial, or not-for-profit sectors.

\section{References}

\begin{mainreferences}
\mainref{1} Orphan Drug Act, Pub. L. No. 97-414, 96 Stat. 2049 (1983). \url{https://www.congress.gov/bill/97th-congress/house-bill/5238/text} (accessed 22 November 2026)

\mainref{2} Griggs RC, Batshaw M, Dunkle M, Gopal-Srivastava R, Kaye E, Krischer J, et al. Clinical research for rare disease: opportunities, challenges, and solutions. Mol Genet Metab. 2009;96(1):20--26. \url{https://doi.org/10.1016/j.ymgme.2008.10.003}

\mainref{3} Tsiatis AA, Davidian M, Zhang M, Lu X. Covariate adjustment for two-sample treatment comparisons in randomized clinical trials: a principled yet flexible approach. Stat Med. 2008;27(23):4658--4677. \url{https://doi.org/10.1002/sim.3113}

\mainref{4} Ye T, Shao J, Yi Y, Zhao Q. Toward better practice of covariate adjustment in analyzing randomized clinical trials. J Am Stat Assoc. 2023;118(544):2370--2382. \url{https://doi.org/10.1080/01621459.2022.2049278}

\mainref{5} Chernozhukov V, Chetverikov D, Demirer M, Duflo E, Hansen C, Newey W, et al. Double/debiased machine learning for treatment and structural parameters. Econom J. 2018;21(1):C1--C68. \url{https://doi.org/10.1111/ectj.12097}

\mainref{6} Benkeser D, van der Laan M. The highly adaptive lasso estimator. In: 2016 IEEE International Conference on Data Science and Advanced Analytics (DSAA). IEEE; 2016. p. 689--696. \url{https://doi.org/10.1109/DSAA.2016.93}

\mainref{7} van der Laan MJ, Rubin D. Targeted maximum likelihood learning. Int J Biostat. 2006;2(1):Article 11. \url{https://doi.org/10.2202/1557-4679.1043}

\mainref{8} van der Laan MJ, Rose S. Targeted Learning: Causal Inference for Observational and Experimental Data. New York: Springer; 2011. \url{https://doi.org/10.1007/978-1-4419-9782-1}

\mainref{9} Haffner ME. Adopting orphan drugs---two dozen years of treating rare diseases. N Engl J Med. 2006;354(5):445--447. \url{https://doi.org/10.1056/NEJMp058317}

\mainref{10} Saltonstall P, Ross H, Kim PT. The Orphan Drug Act at 40: legislative triumph and the challenges of success. Milbank Q. 2024;102(1):83--96. \url{https://doi.org/10.1111/1468-0009.12680}

\mainref{11} US Food and Drug Administration. Designating an Orphan Product: Drugs and Biological Products. \url{https://www.fda.gov/industry/medical-products-rare-diseases-and-conditions/designating-orphan-product-drugs-and-biological-products} (accessed 22 November 2026)

\mainref{12} US Food and Drug Administration. FDA Patient-Focused Drug Development Guidance Series for Enhancing the Incorporation of the Patient's Voice in Medical Product Development and Regulatory Decision Making. \url{https://www.fda.gov/drugs/development-approval-process-drugs/fda-patient-focused-drug-development-guidance-series-enhancing-incorporation-patients-voice-medical} (accessed 22 November 2026)

\mainref{13} US Food and Drug Administration. Rare Pediatric Disease Designation and Priority Review Voucher Programs. \url{https://www.fda.gov/industry/medical-products-rare-diseases-and-conditions/rare-pediatric-disease-designation-and-priority-review-voucher-programs} (accessed 22 November 2026)

\mainref{14} Alira Health. FDA Initiatives and Programs to Support Development of Treatments for Rare Diseases in 2026. \url{https://alirahealth.com/education-hub/fda-initiatives-and-programs-to-support-development-of-treatments-for-rare-diseases-in-2026/} (accessed 22 November 2026)

\mainref{15} US Food and Drug Administration. Accelerating Rare disease Cures (ARC) Program. \url{https://www.fda.gov/about-fda/center-drug-evaluation-and-research-cder/accelerating-rare-disease-cures-arc-program} (accessed 22 November 2026)

\mainref{16} US Food and Drug Administration. FDA Rare Disease Innovation Hub. \url{https://www.fda.gov/industry/medical-products-rare-diseases-and-conditions/fda-rare-disease-innovation-hub} (accessed 22 November 2026)

\mainref{17} US Food and Drug Administration. CDER/CBER Rare Disease Evidence Principles (RDEP). \url{https://www.fda.gov/industry/fda-rare-disease-innovation-hub/cdercber-rare-disease-evidence-principles-rdep} (accessed 22 November 2026)

\mainref{18} US Food and Drug Administration. FY23 BAA Contracts Awards. \url{https://www.fda.gov/media/173465/download} (accessed 22 November 2026)

\mainref{19} US Food and Drug Administration. FY20 BAA Contracts Awards. \url{https://www.fda.gov/media/169579/download} (accessed 22 November 2026)

\mainref{20} US Food and Drug Administration. Rare Disease Regulatory Science Research. \url{https://www.fda.gov/about-fda/accelerating-rare-disease-cures-arc-program/rare-disease-regulatory-science-research} (accessed 22 November 2026)

\mainref{21} US Food and Drug Administration. FY25 BAA Contracts Awards. \url{https://www.fda.gov/media/189908/download} (accessed 22 November 2026)

\mainref{22} US Food and Drug Administration. MOU 225-18-008. \url{https://www.fda.gov/about-fda/non-profit-and-other-mous/mou-225-18-008} (accessed 22 November 2026)

\mainref{23} US Food and Drug Administration. MOU 225-22-011. \url{https://www.fda.gov/about-fda/domestic-mous/mou-225-22-011} (accessed 22 November 2026)

\mainref{24} National Institute of Neurological Disorders and Stroke. FDA and NIH launch public-private partnership for rare neurodegenerative diseases. 2022. \url{https://www.ninds.nih.gov/news-events/press-releases/fda-and-nih-launch-public-private-partnership-rare-neurodegenerative-diseases} (accessed 22 November 2026)

\mainref{25} US Food and Drug Administration. Oncology Center of Excellence. \url{https://www.fda.gov/about-fda/fda-organization/oncology-center-excellence} (accessed 22 November 2026)

\mainref{26} US Food and Drug Administration. Oncology Real World Evidence Program. \url{https://www.fda.gov/about-fda/oncology-center-excellence/oncology-real-world-evidence-program} (accessed 22 November 2026)

\mainref{27} Chen J, Gruber S, Lee H, Chu H, Lee S, Tian H, et al. Use of real-world data and real-world evidence in rare disease drug development: a statistical perspective. Clin Pharmacol Ther. 2025;117(4):946--960. \url{https://doi.org/10.1002/cpt.3576}

\mainref{28} Chen J, Nie L, Lee S, Chu H, Tian H, Wang Y, et al. Challenges and possible strategies to address them in rare disease drug development: a statistical perspective. Clin Pharmacol Ther. 2025;118(1):62--73. \url{https://doi.org/10.1002/cpt.3631}

\mainref{29} Chen J, Di J, Daizadeh N, Lu Y, Wang H, Shen YL, et al. Decentralized clinical trials in the era of real-world evidence: a statistical perspective. Clin Transl Sci. 2025;18(2):e70117. \url{https://doi.org/10.1111/cts.70117}

\mainref{30} Wang H, Daizadeh N, Shen YL, Chen J, Rockhold FW, Pang H, et al. Decentralized clinical trials in the era of real-world evidence: a critical assessment of recent experiences. Clin Transl Sci. 2025;18(9):e70328. \url{https://doi.org/10.1111/cts.70328}

\mainref{31} Lee H, Qiu S, Haupert S, Innes GK, Naumann T, Alemayehu D, et al. Methodological and regulatory considerations for causal AI in drug development. NPJ Digit Med. 2026;9:295. \url{https://doi.org/10.1038/s41746-026-02477-w}

\mainref{32} Patterson MC, Hendriksz CJ, Walterfang M, Sedel F, Vanier MT, Wijburg F. Recommendations for the diagnosis and management of Niemann-Pick disease type C: an update. Mol Genet Metab. 2012;106(3):330--344. \url{https://doi.org/10.1016/j.ymgme.2012.03.012}

\mainref{33} Bianconi SE, Hammond DI, Farhat NY, Dang Do A, Jenkins K, Cougnoux A, et al. Evaluation of age of death in Niemann-Pick disease, type C: utility of disease support group websites to understand natural history. Mol Genet Metab. 2019;126(4):466--469. \url{https://doi.org/10.1016/j.ymgme.2019.02.004}

\mainref{34} US Food and Drug Administration. FDA Briefing Document, NDA 214927, Arimoclomol, Genetic Metabolic Diseases Advisory Committee Meeting, August 2, 2024. \url{https://www.fda.gov/media/180469/download} (accessed 22 November 2026)

\mainref{35} US Food and Drug Administration. Integrated Review, NDA 214927 (Miplyffa, arimoclomol). 2024. \url{https://www.accessdata.fda.gov/drugsatfda_docs/nda/2024/214927Orig1s000IntegratedR.pdf} (accessed 22 November 2026)

\mainref{36} US Food and Drug Administration. Adjusting for Covariates in Randomized Clinical Trials for Drugs and Biological Products: Guidance for Industry. May 2023. \url{https://www.fda.gov/regulatory-information/search-fda-guidance-documents/adjusting-covariates-randomized-clinical-trials-drugs-and-biological-products} (accessed 22 November 2026)

\mainref{37} Zhou T, Gruber S, Lee H, Lee W, Nie L, van der Laan M. Improving efficiency and power in small rare-disease trials through prespecified, data-adaptive covariate adjustment. arXiv:2611.15071 [preprint]. 2026. \url{https://doi.org/10.48550/arXiv.2611.15071}

\mainref{38} Zhou T, Gruber S, Lee H, Lee W, Nie L, van der Laan M. A CV-TMLE global test approach to improve power in rare disease clinical studies with multiple-component endpoints. arXiv:2605.02851 [preprint]. 2026. \url{https://doi.org/10.48550/arXiv.2605.02851}

\mainref{39} Wager S, Athey S. Estimation and inference of heterogeneous treatment effects using random forests. J Am Stat Assoc. 2018;113(523):1228--1242. \url{https://doi.org/10.1080/01621459.2017.1319839}

\mainref{40} Rubin DB. Estimating causal effects of treatments in randomized and nonrandomized studies. J Educ Psychol. 1974;66(5):688--701. \url{https://doi.org/10.1037/h0037350}

\mainref{41} Hern\'an MA, Robins JM. Causal Inference: What If. Boca Raton: Chapman \& Hall/CRC; 2020. \url{https://miguelhernan.org/whatifbook} (accessed 22 November 2026)

\mainref{42} van der Laan MJ, Polley EC, Hubbard AE. Super learner. Stat Appl Genet Mol Biol. 2007;6(1):Article 25. \url{https://doi.org/10.2202/1544-6115.1309}

\mainref{43} Polley EC, van der Laan MJ. Super learner in prediction. U.C. Berkeley Division of Biostatistics Working Paper Series. Working Paper 266. 2010. \url{https://biostats.bepress.com/ucbbiostat/paper266} (accessed 22 November 2026)

\mainref{44} Schuler MS, Rose S. Targeted maximum likelihood estimation for causal inference in observational studies. Am J Epidemiol. 2017;185(1):65--73. \url{https://doi.org/10.1093/aje/kww165}

\mainref{45} O'Brien PC. Procedures for comparing samples with multiple endpoints. Biometrics. 1984;40(4):1079--1087. \url{https://doi.org/10.2307/2531158}

\mainref{46} Holm S. A simple sequentially rejective multiple test procedure. Scand Stat Theory Appl. 1979;6(2):65--70.

\mainref{47} Hochberg Y. A sharper Bonferroni procedure for multiple tests of significance. Biometrika. 1988;75(4):800--802. \url{https://doi.org/10.1093/biomet/75.4.800}

\mainref{48} International Council for Harmonisation of Technical Requirements for Pharmaceuticals for Human Use (ICH). Addendum on Estimands and Sensitivity Analysis in Clinical Trials to the Guideline on Statistical Principles for Clinical Trials E9(R1): ICH Harmonised Guideline. November 2019. \url{https://database.ich.org/sites/default/files/E9-R1_Step4_Guideline_2019_1203.pdf} (accessed 22 November 2026)

\mainref{49} Xu Y, Gruber S, van der Laan MJ. Investigating targeting strategies and truncation in TMLE for the average treatment effect under practical positivity violations. arXiv:2604.20059 [preprint]. 2026. \url{https://doi.org/10.48550/arXiv.2604.20059}

\mainref{50} US Food and Drug Administration. Considerations for the Use of Artificial Intelligence to Support Regulatory Decision-Making for Drug and Biological Products: Draft Guidance for Industry and Other Interested Parties. January 2025. \url{https://www.fda.gov/regulatory-information/search-fda-guidance-documents/considerations-use-artificial-intelligence-support-regulatory-decision-making-drug-and-biological} (accessed 22 November 2026)

\mainref{51} US Food and Drug Administration. Use of Bayesian Methodology in Clinical Trials of Drug and Biological Products: Draft Guidance for Industry. January 2026. \url{https://www.fda.gov/regulatory-information/search-fda-guidance-documents/use-bayesian-methodology-clinical-trials-drug-and-biological-products} (accessed 22 November 2026)

\mainref{52} US Food and Drug Administration. Master Protocols for Drug and Biological Product Development: Draft Guidance for Industry. June 2026. \url{https://www.fda.gov/regulatory-information/search-fda-guidance-documents/master-protocols-drug-and-biological-product-development} (accessed 22 November 2026)

\mainref{53} US Food and Drug Administration. Considerations for the Design and Conduct of Externally Controlled Trials for Drug and Biological Products: Draft Guidance for Industry. February 2023. \url{https://www.fda.gov/regulatory-information/search-fda-guidance-documents/considerations-design-and-conduct-externally-controlled-trials-drug-and-biological-products} (accessed 22 November 2026)
\end{mainreferences}
\end{maintext}

\clearpage
\pdfbookmark[0]{Supplementary material}{supplement}

\begin{center}
{\Large\bfseries Supplementary material for: Accelerating Rare Disease Drug Development Through AI-Enabled Statistical Analysis with TMLE\par}
\vspace{1.2em}
{\large Hana Lee, Tianyue Zhou, Wonyul Lee, Susan Gruber, Mark van der Laan\par}
\end{center}
\vspace{0.5em}

This supplement gives the design, the estimators and tests compared, and the results of the two simulation studies summarized in Section~3.2 of the main text. Appendix~A is adapted from Sections~2, 5, and~6 of the Task~1 paper~\cite{zhou2026task1}, and Appendix~B from Sections~2--4 and Study~1 in Section~6 of the Task~3 paper~\cite{zhou2026cvtmle}; both papers describe the methodology. Estimators, tests, and the Task~3 scenarios are named as in the main text, and Tables~\ref{tabA:candidate_estimators} and~\ref{tabB:sim1-power} give the corresponding names in~\cite{zhou2026task1} and~\cite{zhou2026cvtmle}. Power, Type~I error rates, and coverage are shown as proportions, whereas the main text gives power, and the Task~3 Type~I error rates, in percent. Each appendix keeps the notation of its source paper.

\appendix

\section{Point-treatment simulation (Task~1)}\label{app:A}

This appendix is adapted from Sections~2, 5, and~6 of the Task~1 paper~\cite{zhou2026task1}.

\subsection{Simulation design and data-generating processes}\label{subsec:A_design}

The simulation study is calibrated to NPC-002, a 12-month, randomized, double-blind, placebo-controlled trial of arimoclomol for Niemann--Pick disease type~C (NPC), in which $50$ participants were allocated in a $2{:}1$ ratio stratified by baseline miglustat use~\cite{mengel2021}. The endpoint considered here is the change from baseline in the rescored four-domain NPC Clinical Severity Scale (R4DNPCCSS), the primary endpoint of the resubmitted new drug application~\cite{fda2024briefing,mengel2025}.

Each simulated trial comprises $n=50$ participants. The five baseline covariates, age ($W_1$), sex ($W_2$), years since first symptom ($W_3$), baseline miglustat use ($W_4$), and baseline R4DNPCCSS score ($W_5$), are generated independently as
\begin{equation}\label{eqA:sim_covariates}
\begin{aligned}
W_1 &\sim 2+\mathrm{Binom}(17,\,0.52), & W_2 &\sim \mathrm{Bern}(0.53),\\
W_3 &\sim \mathrm{Gamma}(3.2,\,2.4), & W_4 &\sim \mathrm{Bern}(0.8),\\
W_5 &\sim \mathrm{Uniform}\{0,\dots,20\}.
\end{aligned}
\end{equation}
Here $\mathrm{Gamma}(3.2,\,2.4)$ denotes the Gamma distribution with shape $3.2$ and scale $2.4$. The covariate distributions are based on the marginal summaries reported for NPC-002~\cite{mengel2021,mengel2025}. As in the trial, participants are randomized to arimoclomol ($A=1$) or placebo ($A=0$) in a $2{:}1$ ratio within each stratum of $W_4$.

The outcome $Y$ is the change in R4DNPCCSS from baseline to month 12. We consider two data-generating processes (DGPs) that differ in how $Y$ depends on the covariates. Under DGP~1, a linear adjustment for the prognostic covariates is efficient:
\begin{equation}\label{eqA:dgp1}
Y = 4.964 + 0.2\,W_3 - 2\,W_4 - 0.3\,W_5 + \tau A + \varepsilon,
\end{equation}
where $\varepsilon\sim N(0,\,1.3^2)$. Under DGP~2, years since first symptom and the baseline score have nonlinear effects, so the efficiency of an adjustment also depends on its functional form:
\begin{equation}\label{eqA:dgp2}
Y = 0.818 + 2.5\,\expit\!\left(\frac{W_3-6}{1.5}\right) - 2\,W_4 + 0.7\,W_5 - 0.0425\,W_5^2 + \tau A + \varepsilon,
\end{equation}
where $\expit(x)=\{1+\exp(-x)\}^{-1}$. Because the treatment effect is additive, the average treatment effect (ATE) equals $\tau$. Each DGP is simulated in an effect setting with $\tau=-1.3$, within the range of treatment effects on the R4DNPCCSS estimated for the trial, from about $-1.2$ to $-1.7$ across estimands~\cite{fda2024briefing,mengel2025}, and in a null setting with $\tau=0$, giving four scenarios. DGP~1 and DGP~2 correspond to Tables~1 and~2 of the main text, respectively. The R code for the simulation study is publicly available at \url{https://github.com/tzhou2801/P-TMLE_rare_diseases}.

\subsection{Candidate estimators and inference procedures}\label{subsec:A_estimators}

The treatment mechanism $g_0(a \mid W) = \mathbb{P}(A=a \mid W)$, $a\in\{0,1\}$, is known by trial design. For simplicity, we assume that the outcome is fully observed for every participant. TMLE+SL denotes targeted maximum likelihood estimation (TMLE) with the Super Learner, as in~\cite{zhou2026task1}. TMLE+SL data-adaptively estimates the outcome regression and the treatment mechanism with the Super Learner~\cite{vdl2007superlearner,balzer2016} and then applies the targeting step, which removes the bias and ensures asymptotic linearity.

The Super Learner is an ensemble machine-learning algorithm grounded in loss-based estimation theory~\cite{vdl2007superlearner}. Its inputs are a library of candidate prediction algorithms (such as parametric regressions or nonparametric machine-learning methods), a loss function used to evaluate their performance, and a cross-validation scheme. In $V$-fold cross-validation, the observations are partitioned into $V$ folds, each of which serves in turn as the validation fold. Each algorithm is fit on the other $V-1$ folds, and its loss is evaluated on the validation fold. Its cross-validated risk is the average of these losses over all $n$ observations. The Super Learner then returns a regression fit, either the single candidate with the smallest cross-validated risk (the discrete Super Learner) or the weighted combination of candidates that minimizes this risk (the ensemble Super Learner). Following the principle of empirical efficiency maximization~\cite{rubin2008eem,balzer2016}, we adopt the squared efficient influence curve ($\mathrm{eIC}^2$) evaluated at the known $g_0$ as the loss function for each candidate. The risk then corresponds to the asymptotic variance of the TMLE based on that candidate; its cross-validated estimate is given in Section~5.1 of~\cite{zhou2026task1}.

Even when the outcome regression is estimated with the Super Learner, the limited degrees of freedom available in a small sample may prevent the fit from fully capturing the true covariate--outcome relationship. For example, it may not be possible to include all prognostic covariates or to represent nonlinear relationships. In this case, targeting with an estimate of the known treatment mechanism provides additional degrees of freedom to recover part of what the fitted outcome regression misses and can thereby further improve efficiency~\cite{vdlrobins2003,balzer2016}. Given the fitted outcome regression, TMLE+SL evaluates the candidate estimators of the treatment mechanism with the same loss function. Algorithm~1 of~\cite{zhou2026task1} summarizes the complete procedure. To guard against potential overfitting of the nuisance estimators, we use the cross-validated influence-curve variance~\cite{balzer2016}. Each observation's influence curve is evaluated at the fits obtained outside its fold, and the sample variance of these evaluations divided by $n$ estimates the variance of the TMLE.

As shown in Section~4 of~\cite{zhou2026task1}, the unadjusted and analysis of covariance (ANCOVA) estimators are special cases of TMLE, so all five candidate estimators in Table~\ref{tabA:candidate_estimators} can be viewed as TMLEs that differ only in how they estimate the outcome regression and the treatment mechanism. ANCOVA1 is correctly specified under DGP~1 but adjusts for the prognostic covariates with a misspecified functional form under DGP~2. ANCOVA2 adjusts only for the stratification factor and the baseline score, omitting the prognostic covariate $W_3$.

\begin{table}[!htbp]
\centering
\begin{threeparttable}
\caption{Candidate estimators.}
\label{tabA:candidate_estimators}
\small
\setlength{\tabcolsep}{6pt}
\begin{tabular}{@{}l >{\raggedright\arraybackslash}p{0.20\textwidth} >{\raggedright\arraybackslash}p{0.33\textwidth} >{\raggedright\arraybackslash}p{0.28\textwidth}@{}}
\toprule
Estimator & Name in~\cite{zhou2026task1} & Outcome regression & Treatment mechanism \\
\midrule
Unadjusted & Unadjusted & Linear working model containing $A$ & Known $g_0$ \\
ANCOVA1 & ANCOVA($W_3,W_4,W_5$) & Linear working model containing $A$, $W_3$, $W_4$, and $W_5$ & Known $g_0$ \\
ANCOVA2 & ANCOVA($W_4,W_5$) & Linear working model containing $A$, $W_4$, and $W_5$ & Known $g_0$ \\
TMLE1 & TMLE+SL ($g_0$) & Discrete Super Learner over the $32$ linear working models containing $A$ and a subset of $\{W_1,\dots,W_5\}$, and a LASSO regression & Known $g_0$ \\
TMLE2 & TMLE+SL ($g_n$) & Same as TMLE1 & Discrete Super Learner over the known $g_0$ and logistic LASSO regressions of $A$ on main terms and hinge functions, at several penalty levels \\
\bottomrule
\end{tabular}
\begin{tablenotes}[flushleft]
\footnotesize
\item \textit{Note.} $W_1$, age; $W_2$, sex; $W_3$, years since first symptom; $W_4$, baseline miglustat use; $W_5$, baseline R4DNPCCSS score; $A$, treatment; $g_0$, the known treatment mechanism; $g_n$, the treatment mechanism selected by the Super Learner (the known $g_0$ or an estimate); LASSO, least absolute shrinkage and selection operator. Adapted from~\cite{zhou2026task1}.
\end{tablenotes}
\end{threeparttable}
\end{table}

TMLE1 estimates the outcome regression with the discrete Super Learner, using the cross-validated $\mathrm{eIC}^2$ risk at the known $g_0$ with $V=25$ folds. Because prior knowledge may not indicate which adjustment set to use, the library contains the linear working models for all $32$ subsets of $\{W_1,\dots,W_5\}$, among them the unadjusted and both ANCOVA working models. We also add a least absolute shrinkage and selection operator (LASSO) regression~\cite{tibshirani1996} on all five covariates, with the intercept and treatment term left unpenalized. The library includes a correctly specified working model under DGP~1 but not under DGP~2.

TMLE2 uses the outcome regression of TMLE1 and further estimates the treatment mechanism with the discrete Super Learner (Algorithm~1 of~\cite{zhou2026task1}). The library for the treatment mechanism comprises the known $g_0$ and logistic LASSO regressions of treatment, at several penalty levels, on the main terms $W_1,\dots,W_5$ and hinge functions of $W_1$, $W_3$, and $W_5$ with knots at their sample medians. The hinge functions are included so that the targeting step can capture nonlinearity in the covariate--outcome relationship that the linear outcome working models cannot represent.

Inference for all estimators uses the cross-validated influence-curve variance. The influence curve of TMLE2 also accounts for the estimation of the treatment mechanism~\cite{vdlrobins2003}. Confidence intervals and two-sided tests use a Student $t$ reference distribution with $n-2$ degrees of freedom.

\subsection{Results}\label{subsec:A_results}

Tables~\ref{tabA:dgp1} and~\ref{tabA:dgp2} report the bias, standard deviation (SD), mean squared error (MSE), confidence interval coverage, power, and Type I error rate of each estimator for DGP~1 and DGP~2. Within each DGP, the effect and null settings share the same covariates, treatment assignments, errors, and cross-validation folds, differing only in the value of $\tau$. Each outcome in the effect setting therefore equals the corresponding outcome in the null setting plus $\tau A$. As a result, bias, SD, MSE, and coverage agree in the two settings to the reported precision and are shown once, whereas power and the Type I error rate are specific to the effect and null settings, respectively. In both DGPs, all five estimators have negligible bias and maintain nominal coverage and Type I error control. In particular, TMLE+SL preserves valid inference despite estimating its nuisance functions data-adaptively.

\begin{figure}[!htbp]
\centering
\includegraphics[width=0.75\linewidth]{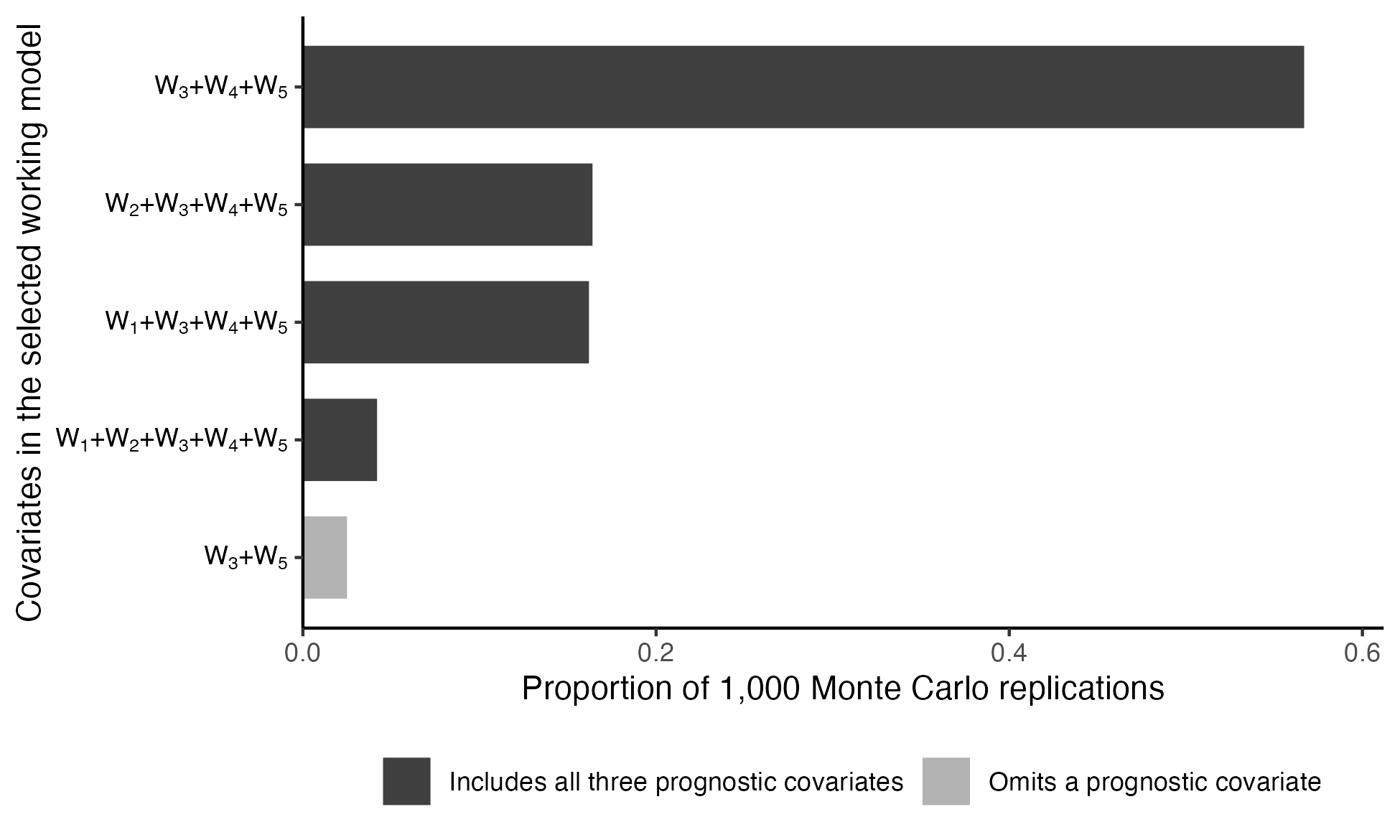}
\caption{Covariates in the outcome working model selected by TMLE1 under DGP~1 (effect setting): the proportion of $1{,}000$ Monte Carlo replications in which each covariate set was selected. A LASSO selection is counted by the covariates it retained, and sets selected in fewer than $2\%$ of replications are omitted. Dark bars mark sets that include all three prognostic covariates. Adapted from~\cite{zhou2026task1}.}
\label{figA:selection_dgp1}
\end{figure}

Under DGP~1, TMLE1 performs comparably to ANCOVA1, the correctly specified and therefore efficient adjustment, in both precision and power. It is also considerably more efficient and powerful than the unadjusted estimator and ANCOVA2, which omits the prognostic covariate $W_3$. As Fig.~\ref{figA:selection_dgp1} shows, the discrete Super Learner selects a working model that includes all three prognostic covariates in most replications (93.5\%), most often exactly $W_3$, $W_4$, and $W_5$. In the remaining 6.5\% of replications, the selected working model omits one of the three. TMLE2 is slightly less efficient and powerful than TMLE1. Even so, TMLE2 retains a clear advantage over the unadjusted estimator and ANCOVA2.

\begin{table}[!htbp]
\centering
\begin{threeparttable}
\caption{Simulation results under DGP~1 ($n=50$; $1{,}000$ Monte Carlo replications).}
\label{tabA:dgp1}
\small
\setlength{\tabcolsep}{5pt}
\begin{tabular}{lrrrrrr}
\toprule
Estimator & Bias & SD & MSE & Coverage & Power & \shortstack{Type I\\error rate} \\
\midrule
Unadjusted & $-0.008$ & $0.738$ & $0.545$ & $0.956$ & $0.362$ & $0.044$ \\
ANCOVA1 & $0.001$ & $0.389$ & $0.152$ & $0.965$ & $0.878$ & $0.035$ \\
ANCOVA2 & $-0.009$ & $0.472$ & $0.223$ & $0.958$ & $0.760$ & $0.042$ \\
TMLE1 & $0.004$ & $0.399$ & $0.159$ & $0.959$ & $0.877$ & $0.041$ \\
TMLE2 & $0.001$ & $0.414$ & $0.172$ & $0.964$ & $0.826$ & $0.036$ \\
\bottomrule
\end{tabular}
\begin{tablenotes}[flushleft]
\footnotesize
\item \textit{Note.} SD, standard deviation of the estimates over the $1{,}000$ replications; $\mathrm{MSE} = \mathrm{bias}^2 + \mathrm{SD}^2$. Coverage refers to $95\%$ confidence intervals. Power is computed in the effect setting ($\tau=-1.3$) and the Type I error rate in the null setting ($\tau=0$), both for two-sided tests at the $5\%$ level. DGP~1 corresponds to Table~1 of the main text. Adapted from~\cite{zhou2026task1}.
\end{tablenotes}
\end{threeparttable}
\end{table}

\begin{table}[!htbp]
\centering
\begin{threeparttable}
\caption{Simulation results under DGP~2 ($n=50$; $1{,}000$ Monte Carlo replications).}
\label{tabA:dgp2}
\small
\setlength{\tabcolsep}{5pt}
\begin{tabular}{lrrrrrr}
\toprule
Estimator & Bias & SD & MSE & Coverage & Power & \shortstack{Type I\\error rate} \\
\midrule
Unadjusted & $-0.019$ & $0.687$ & $0.472$ & $0.962$ & $0.413$ & $0.038$ \\
ANCOVA1 & $-0.012$ & $0.591$ & $0.350$ & $0.966$ & $0.534$ & $0.034$ \\
ANCOVA2 & $-0.022$ & $0.634$ & $0.403$ & $0.959$ & $0.503$ & $0.041$ \\
TMLE1 & $-0.038$ & $0.618$ & $0.384$ & $0.946$ & $0.570$ & $0.054$ \\
TMLE2 & $-0.022$ & $0.503$ & $0.253$ & $0.954$ & $0.677$ & $0.046$ \\
\bottomrule
\end{tabular}
\begin{tablenotes}[flushleft]
\footnotesize
\item \textit{Note.} SD, standard deviation of the estimates over the $1{,}000$ replications; $\mathrm{MSE} = \mathrm{bias}^2 + \mathrm{SD}^2$. Coverage refers to $95\%$ confidence intervals. Power is computed in the effect setting ($\tau=-1.3$) and the Type I error rate in the null setting ($\tau=0$), both for two-sided tests at the $5\%$ level. DGP~2 corresponds to Table~2 of the main text. Adapted from~\cite{zhou2026task1}.
\end{tablenotes}
\end{threeparttable}
\end{table}

Under DGP~2, TMLE1 achieves efficiency similar to that of ANCOVA1, the most efficient of the three fixed analyses, and greater power than the other two. TMLE2 yields the most precise estimates and the highest power of all five estimators.

\FloatBarrier

\section{Multiple-endpoint simulation (Task~3)}\label{app:B}

This appendix is adapted from Sections~2--4 and Study~1 in Section~6 of the Task~3 paper~\cite{zhou2026cvtmle}.

\subsection{Simulation design}\label{subsec:B_design}

Study~1 of~\cite{zhou2026cvtmle} uses a linear data-generating process (DGP) to compare the stabilized cross-validated TMLE (CV-TMLE) global test proposed there, called CV-TMLE in the main text and below, with commonly used global tests and multiplicity adjustment procedures under different treatment effect patterns, isolating the effect of the testing procedure by holding the covariate-adjustment method (TMLE) fixed across all comparators.
All simulations use seed 202701 and 1{,}000 replications for full reproducibility, with all tests applied at the one-sided level $\gamma = 0.025$.
The R code for the simulation studies of~\cite{zhou2026cvtmle} is publicly available at \url{https://github.com/tzhou2801/CV-TMLE_global_test}.

We generate $n = 50$ independent observations with $K = 2$ continuous outcomes from the following DGP:
\begin{align}
  W_1 &\sim \mathrm{Uniform}\{5, \ldots, 18\}, \quad W_2 \sim \mathrm{Bernoulli}\bigl(\mathrm{expit}(0.3)\bigr), \label{eqB:sim1-covariates} \\
  A &\sim \mathrm{Bernoulli}(0.5), \label{eqB:sim1-treatment} \\
  Y_k &= 1 + \beta_{A,k}\, A + \beta_{W_1,k}\, W_1 + \beta_{W_2,k}\, W_2 + \varepsilon_k, \quad \varepsilon_k \overset{\mathrm{iid}}{\sim} N(0,1), \quad k = 1, 2, \label{eqB:sim1-outcome}
\end{align}
where $W_1$ and $W_2$ are baseline covariates, $A$ is the treatment indicator under 1:1 randomization, and the covariate effects are set to $(\beta_{W_1,1}, \beta_{W_1,2}) = (-0.1, -0.05)$ and $(\beta_{W_2,1}, \beta_{W_2,2}) = (0.6, 0.3)$.
We consider four treatment effect configurations to assess Type~I error control and power under varying alternatives:
the global null (S1 in~\cite{zhou2026cvtmle}) sets $\beta_{A,1} = \beta_{A,2} = 0$;
the equal moderate effect scenario (S3) sets $\beta_{A,1} = \beta_{A,2} = 0.5$;
the single strong effect scenario (S2) sets $\beta_{A,1} = 1.0$, $\beta_{A,2} = 0$;
and the strong unequal effects scenario (S4) sets $\beta_{A,1} = 0.8$, $\beta_{A,2} = 0.2$.

\subsection{Testing procedures compared}\label{subsec:B_methods}

Each outcome is oriented so that larger values indicate a more favorable response.
The propensity score $g_0(1 \mid W) = P(A = 1 \mid W)$ is known by design; in a trial with a 1:1 randomization ratio, $g_0(1 \mid W) = 0.5$ for all $W$.
The primary inferential question is whether the treatment provides benefit on at least one endpoint. We formalize this as a one-sided global null test:
\begin{equation}\label{eqB:global-null}
  H_0 : \psi_k \leq 0 \;\;\text{for all } k = 1, \ldots, K
  \qquad \text{versus} \qquad
  H_1 : \psi_k > 0 \;\;\text{for some } k,
\end{equation}
where $\psi_k$ is the average treatment effect (ATE) for endpoint $k$.
Rejection of $H_0$ supports the conclusion that treatment improves at least one endpoint, but does not identify which endpoint(s) are improved.

We construct a global test by combining endpoint-specific effects into a single summary. For a weight vector $\alpha = (\alpha_1, \ldots, \alpha_K)^\top$ on the simplex $\Delta^{K-1} = \{ \alpha \in \mathbb{R}^K : \alpha_k \geq 0,\; \sum_k \alpha_k = 1 \}$, define the composite ATE $\psi_\alpha = \sum_{k=1}^K \alpha_k\, \psi_k$.
The CV-TMLE procedure has three conceptual components: (i) a criterion for selecting optimal composite weights that maximize the signal-to-noise ratio of the resulting test, (ii) a cross-validation structure that separates weight learning from estimation and inference, and (iii) a stabilization mechanism that ensures Type~I error control when the weight optimization is degenerate under the null.
In our setting, the composite endpoint weights define the target parameter and are learned from the data; the cross-validated TMLE framework naturally accommodates this by learning the weights and fitting nuisance parameters on training folds and performing the targeting step and parameter evaluation on validation folds, producing a final cross-validated estimate with valid inference~\cite{zheng2011cvtmle,vanderlaan2015optimal,hubbard2016,vanderlaan2018}.
We resolve the non-uniqueness problem under the null (Section~4.4 of~\cite{zhou2026cvtmle}) by introducing a shrinkage step that blends the data-adaptive weights with prespecified reference weights.
The shrinkage is governed by the strength of the evidence for a treatment effect, as measured by the training-fold $p$-value.
The procedure involves three user-specified quantities: the reference weights $\aref$, the shrinkage constant $C$, and the number of cross-validation folds $V$.
The default reference weights $\aref = (1/K, \ldots, 1/K)$ correspond to the O'Brien test and represent a natural, interpretable baseline.
The constant $C$ controls the rate of shrinkage toward the reference weights; the training-fold $p$-value and the shrinkage formula are given in Section~4.5 of~\cite{zhou2026cvtmle}.
The CV-TMLE test statistic (Section~4.3 of~\cite{zhou2026cvtmle}) is referred to a $t$-distribution with $\nu$ degrees of freedom following the small-sample correction of Logan and Tamhane~\cite{logan2004}.

We compare CV-TMLE with three commonly used approaches: the O'Brien ordinary least squares (OLS) global test~\cite{obrien1984}, and the Holm step-down~\cite{holm1979} and Hochberg step-up~\cite{hochberg1988} multiplicity adjustment procedures.
The O'Brien OLS test is applied to TMLE estimates, with the influence-curve-based covariance matrix used for variance estimation (Section~3.5 of~\cite{zhou2026cvtmle}).
The Holm and Hochberg procedures are applied to individual $t$-statistics constructed from the endpoint-specific TMLE estimates.
While one can use a multiple testing procedure as a global test by rejecting the global null whenever at least one adjusted $p$-value is significant, this ``reject-if-any'' construction does not pool evidence across endpoints and can be conservative when treatment effects are moderate and diffuse.
CV-TMLE uses $V = 10$ folds, stabilization constant $C = 0.25$, and equal reference weights $\aref = (0.5, 0.5)$ corresponding to the O'Brien aggregation.
All four methods use TMLE with a correctly specified outcome model and the known propensity score $g_0 = 0.5$ for covariate adjustment, so that the comparison isolates the effect of the testing procedure. The small-sample $t$-distribution calibration is used for all methods.
We note that this setup is somewhat idealized: in practice, the true outcome model is unknown, and it is encouraged to use the Super Learner~\cite{vdl2007superlearner} to avoid model misspecification.

\subsection{Results}\label{subsec:B_results}

Table~\ref{tabB:sim1-power} reports the Type~I error and power across all four scenarios.
Under the global null, all methods control the Type~I error rate at the nominal level.
When effects are equal and moderate, the O'Brien OLS test is most powerful, followed by CV-TMLE.
When the treatment effect is concentrated on a single endpoint, and likewise under strong unequal effects, CV-TMLE achieves the highest power.
Across all scenarios, CV-TMLE is the only method that remains competitive regardless of the unknown treatment effect pattern.

\begin{table}[!htbp]
\centering
\begin{threeparttable}
\caption{Type~I error and power under the Study~1 DGP ($n = 50$, $\gamma = 0.025$, 1{,}000 replications).}
\label{tabB:sim1-power}
\small
\begin{tabular}{lcccccc}
\toprule
Scenario & Label in~\cite{zhou2026cvtmle} & $(\beta_{A,1}, \beta_{A,2})$ & O'Brien & Holm & Hochberg & CV-TMLE \\
\midrule
Global null (Type~I error) & S1 & $(0, 0)$     & 0.022 & 0.021 & 0.021 & 0.023 \\
Equal moderate effect      & S3 & $(0.5, 0.5)$ & 0.645 & 0.472 & 0.487 & 0.562 \\
Single strong effect       & S2 & $(1.0, 0)$   & 0.657 & 0.858 & 0.858 & 0.873 \\
Strong unequal effects     & S4 & $(0.8, 0.2)$ & 0.648 & 0.668 & 0.672 & 0.700 \\
\bottomrule
\end{tabular}
\begin{tablenotes}[flushleft]
\footnotesize
\item \textit{Note.} Entries are empirical rejection rates over 1{,}000 replications. Type~I error rate is reported under the global null. $\gamma$ = one-sided significance level; $(\beta_{A,1}, \beta_{A,2})$ are the treatment effects on endpoints $Y_1$ and $Y_2$ in the linear outcome model. All four tests use TMLE-based covariate adjustment. CV-TMLE is the stabilized CV-TMLE of~\cite{zhou2026cvtmle}. Adapted from~\cite{zhou2026cvtmle}.
\end{tablenotes}
\end{threeparttable}
\end{table}

\FloatBarrier

\end{document}